\documentclass[aps,prl,twocolumn,superscriptaddress,showpacs,floatfix]{revtex4-2}
\usepackage{lmodern}
\usepackage[T1]{fontenc}
\usepackage{amsmath,amssymb,bm}
\usepackage{booktabs}
\usepackage[colorlinks=true,linkcolor=blue,citecolor=blue,urlcolor=blue]{hyperref}
\newcommand{\dd}{\mathrm{d}}
\newcommand{\kB}{k_{\mathrm{B}}}
\newcommand{\lP}{\ell_{\mathrm{P}}}
\newcommand{\MP}{M_{\mathrm{P}}}
\newcommand{\TP}{T_{\mathrm{P}}}
\newcommand{\rhoP}{\rho_{\mathrm{P}}}
\newcommand{\EH}{\mathrm{EH}}
\newcommand{\env}{\mathrm{env}}
\newcommand{\dec}{\mathrm{dec}}
\newcommand{\lb}{\bar\lambda}
\renewcommand{\Im}{\operatorname{Im}}
\renewcommand{\Re}{\operatorname{Re}}

\begin{document}

\title{Quantum Brownian motion of geometry}

\author{A. H. Castro Neto}
\affiliation{Institute for Functional Intelligent Materials, National University of Singapore, 4 Science Drive 2, Singapore 117544}
\affiliation{Department of Materials Science and Engineering,\\ National University of Singapore, Singapore 117575}
\affiliation{Department of Physics, National University of Singapore, Singapore 117551}

\date{September 25, 2026}

\begin{abstract}
We show that, to leading order in Newton's constant $G$, each transverse-traceless mode of the metric coupled to matter is a Caldeira--Leggett oscillator of mass $c^2V/32\pi G$, linearly coupled to the anisotropic stress of matter. General covariance and the equivalence principle fix the mass, the coupling, and hence every number that follows: the theory has no adjustable parameters. The fluctuation-dissipation theorem gives its friction, which for a viscous medium is Hawking's damping rate $16\pi G\eta/c^2$, and its decoherence exponent, the thermal occupation times the accumulated damping. This defines a decoherence length for vacuum-level geometry, bounded below by $[M_{\mathrm P}^2c^3/(8\pi\int G_\infty k_{\mathrm B}T\,\mathrm{d}t)]^{1/2}$ in any relaxational environment with high-frequency shear modulus $G_\infty$. We discuss the consequences for terrestrial, stellar, and cosmological environments. Once modes decohere, each region of the universe carries one particular realization of the metric fluctuations, with the same mean and statistics but a different pattern, just as our Hubble patch carries one realization of the primordial perturbations, with cosmic variance measuring the spread between patches. In this sense decoherence produces different classical metrics in different places.
\end{abstract}

\maketitle

\textit{Introduction.}---In canonical quantum gravity the state of the universe is a wave functional $\Psi[\gamma_{ij},\varphi]$ of the spatial metric $\gamma_{ij}$ and of the matter fields $\varphi$, annihilated by the Hamiltonian constraint \cite{DeWitt1967,HartleHawking1983}. Such a state assigns amplitudes to entire geometries, yet every observation is described by a single classical metric. For macroscopic variables the emergence of classical behavior is understood as decoherence by an environment \cite{JoosZeh1985,Zurek2003}, and its paradigmatic solvable model is that of Caldeira and Leggett (CL) \cite{CL1981,CL1983AP,CL1983Physica}: a coordinate coupled linearly to a bath of oscillators acquires friction and loses coherence, and the fluctuation-dissipation theorem (FDT) ties the two together \cite{FeynmanVernon1963,Leggett1987,Weiss2012,Caldeira2014}. Its predictions for macroscopic quantum tunneling were confirmed in Josephson junctions \cite{Martinis1987}.

In this Letter we show that the transverse-traceless (TT) sector of geometry coupled to matter is, mode by mode and to leading order in $G$, a CL system in which every ingredient is fixed by the Einstein--Hilbert (EH) action and the equivalence principle (Table~\ref{tab:dict}). Geometry has been treated as an open system before. Hu and Sinha derived a fluctuation-dissipation relation for Bianchi I minisuperspace with quantum matter as the environment \cite{HuSinha1995}; the noise kernel of the stress tensor is the central object of stochastic gravity \cite{HuVerdaguer2008}; decoherence in quantum cosmology \cite{Halliwell1989,Kiefer1992,KPS1998,KieferQG} and gravitational decoherence of matter \cite{AnastopoulosHu2013,Blencowe2013} have long histories; and Takeda and Tanaka have computed the decoherence of gravitational waves by a thermal scalar field \cite{TakedaTanaka2025}. The mapping adds a parameter-free dictionary valid for any environment, which enters only through its TT stress response. Three consequences follow: the friction of a geometric mode is Hawking's damping of gravitational waves \cite{Hawking1966}, as the Kubo relation for the shear viscosity requires \cite{PSS2001,KSS2005}; its decoherence exponent is the thermal occupation times the accumulated damping; and decoherence defines a length, bounded below in every relaxational environment by Eq.~(\ref{eq:lmin}), that depends explicitly on $G$. Because that length depends on the local environment, decoherence leaves different regions of the universe with different realizations of classical geometry about a common mean.

We use signature $(-,+,+,+)$, coordinates $x^\mu=(ct,\mathbf{x})$, $\dd^4x=c\,\dd t\,\dd^3x$, and Planck units $\lP=(\hbar G/c^3)^{1/2}$, $\MP=(\hbar c/G)^{1/2}$, $\TP=\MP c^2/\kB$, and $\rhoP=\MP/\lP^3$. A mode of wave number $k$ has angular frequency $\omega=ck$ and reduced wavelength $\lb=1/k$; $a$ is the scale factor and $H=\dot a/a$ the Hubble rate.

\textit{The Caldeira--Leggett model.}---A coordinate $q$ with momentum $p$, mass $M$, and potential $V(q)$ couples to oscillators with coordinates $x_\alpha$, momenta $p_\alpha$, masses $m_\alpha$, and frequencies $\omega_\alpha$,
\begin{align}
H={}&\frac{p^2}{2M}+V(q)+\sum_\alpha\left[\frac{p_\alpha^2}{2m_\alpha}+\frac12 m_\alpha\omega_\alpha^2x_\alpha^2\right]\nonumber\\
&-q\sum_\alpha C_\alpha x_\alpha+\Delta V(q),
\label{eq:CL}
\end{align}
with coupling constants $C_\alpha$ and the counterterm $\Delta V=q^2\sum_\alpha C_\alpha^2/2m_\alpha\omega_\alpha^2$. The bath enters only through $J(\omega)=(\pi/2)\sum_\alpha(C_\alpha^2/m_\alpha\omega_\alpha)\delta(\omega-\omega_\alpha)$. For Ohmic friction, $J=M\gamma\omega$, the force $\xi=\sum_\alpha C_\alpha x_\alpha$ of a bath at temperature $T\gg\hbar\omega_\alpha/\kB$ has $\langle\xi(t)\xi(t')\rangle=2M\gamma\kB T\,\delta(t-t')$, and a superposition of positions separated by $\Delta q$ decays at the rate \cite{Zurek2003,CL1983Physica}
\begin{equation}
\Gamma_\dec=M\gamma\kB T(\Delta q)^2/\hbar^2.
\label{eq:Gdec}
\end{equation}

\textit{The coupling.}---Write $S=S_\EH+S_m[g,\varphi]$, with $S_\EH=(c^3/16\pi G)\int\dd^4x\sqrt{-g}\,R$, and expand $g_{\mu\nu}=\bar g_{\mu\nu}+h_{\mu\nu}$ about a classical background. By the equivalence principle matter couples to geometry only through $g_{\mu\nu}$. With the Hilbert stress tensor $T^{\mu\nu}=(2c/\sqrt{-g})\,\delta S_m/\delta g_{\mu\nu}$, whose $T^{00}$ is the energy density, the matter action is $S_m[\bar g+h]=S_m[\bar g]+(1/2c)\int\dd^4x\sqrt{-\bar g}\,h_{\mu\nu}T^{\mu\nu}+O(h^2)$ identically. For TT perturbations, $h_{0\mu}=0$, $\partial_ih_{ij}=0$, $h_{ii}=0$, on a flat background or in a local inertial frame much smaller than $c/H$,
\begin{equation}
S_{\mathrm{int}}=\frac12\int\dd t\,\dd^3x\;h_{ij}(t,\mathbf{x})\,T^{ij}(t,\mathbf{x}).
\label{eq:Sint}
\end{equation}
Equation~(\ref{eq:Sint}) contains no adjustable parameter. Gauge invariance under $h_{\mu\nu}\to h_{\mu\nu}+\bar\nabla_\mu\zeta_\nu+\bar\nabla_\nu\zeta_\mu$ requires the source to be the total conserved stress tensor, so all forms of matter couple with the same strength \cite{Weinberg1964}. The Newtonian limit, $h_{00}=-2\Phi/c^2$ and $T^{00}=\rho c^2$ for dust, gives $-\int\dd t\,\dd^3x\,\rho\Phi$, with gravitational mass equal to inertial mass, which fixes the factor $\frac12$. Newton's constant appears only in the kinetic term of $h_{ij}$. Nonminimal couplings such as $\xi_RR\phi^2$ change $T^{ij}$ by $(\partial_i\partial_j-\delta_{ij}\nabla^2)F$ and $\delta_{ij}\partial_t^2F$, which do not couple to TT fields. Corrections are of order $h^2$, which renormalize the background and are the analog of $\Delta V$, and of relative order $(H\lb/c)^2$ (End Matter).

Consider one TT mode of wave vector $\mathbf{k}$ in a volume $V\gg k^{-3}$ containing matter in local equilibrium at temperature $T$,
\begin{equation}
h_{ij}(\mathbf{x},t)=q(t)\,\varepsilon_{ij}\cos(\mathbf{k}\cdot\mathbf{x}),\qquad \varepsilon_{ij}\varepsilon_{ij}=2,
\label{eq:mode}
\end{equation}
with $q$ dimensionless and $\varepsilon_{ij}$ a real, constant polarization tensor, $k_i\varepsilon_{ij}=\varepsilon_{ii}=0$. The quadratic EH action for TT fields, $(c^2/64\pi G)\int\dd t\,\dd^3x\,[\dot h_{ij}\dot h_{ij}-c^2\partial_lh_{ij}\partial_lh_{ij}]$, whose energy density is the standard $(c^2/32\pi G)\langle\dot h_{ij}\dot h_{ij}\rangle$, reduces to
\begin{equation}
S_q=\frac12M\int\dd t\,(\dot q^2-\omega^2q^2),\qquad M=\frac{c^2V}{32\pi G}.
\label{eq:M}
\end{equation}
Newton's constant enters as the inverse stiffness of the oscillator: geometry is stiff because $G$ is small. Equation~(\ref{eq:Sint}) becomes the CL coupling $q\,X$, with bath operator
\begin{equation}
X(t)=\frac12\int_V\dd^3x\;\varepsilon_{ij}T^{ij}(\mathbf{x},t)\cos(\mathbf{k}\cdot\mathbf{x}).
\label{eq:X}
\end{equation}
Only the anisotropic stress couples. A static mass density does not couple to TT geometry, and for nonrelativistic matter with velocities $v$ the anisotropic stress is of order $\rho v^2$, so decoherence of geometry is controlled by the transport properties of the environment, not by its density.

Tracing over matter gives the Feynman--Vernon functional $\mathcal{F}[h,h']=\langle\mathcal{T}_C\exp\{(i/\hbar)(S_{\mathrm{int}}[h]-S_{\mathrm{int}}[h'])\}\rangle_\env$, with $\mathcal{T}_C$ ordering along the closed time path \cite{FeynmanVernon1963,HPZ1992}. To second order in $h$,
\begin{align}
|\mathcal{F}[h,h']|=\exp\Big[&-\frac{1}{8\hbar^2}\iint\dd t\,\dd^3x\,\dd t'\,\dd^3y\nonumber\\
&\times\Delta h_{ij}(t,\mathbf{x})\,N^{ijkl}(t,\mathbf{x};t',\mathbf{y})\,\Delta h_{kl}(t',\mathbf{y})\Big],
\label{eq:FV}
\end{align}
with $\Delta h=h-h'$ and the noise kernel $N^{ijkl}=\frac12\langle\{T^{ij},T^{kl}\}\rangle_\env-\langle T^{ij}\rangle_\env\langle T^{kl}\rangle_\env$ of stochastic gravity \cite{HuVerdaguer2008}. The prefactor is $\frac12\times(\frac12)^2$, the second factor coming from Eq.~(\ref{eq:Sint}). The truncation is exact at leading order in $G$, because higher cumulants of $X$ enter with higher powers of the vacuum width $(\Delta q)^2\sim\hbar/M\omega\propto G/V$ (End Matter).

\textit{Friction.}---In fluctuating hydrodynamics \cite{LandauFluid} the random stress $s_{ij}$ of a fluid with shear viscosity $\eta$ obeys
\begin{align}
\langle s_{ij}(\mathbf{x},t)s_{kl}(\mathbf{x}',t')\rangle={}&2\kB T\eta\left(\delta_{ik}\delta_{jl}+\delta_{il}\delta_{jk}-\tfrac23\delta_{ij}\delta_{kl}\right)\nonumber\\
&\times\delta^3(\mathbf{x}-\mathbf{x}')\,\delta(t-t').
\label{eq:hydro}
\end{align}
Inserting Eq.~(\ref{eq:hydro}) into Eq.~(\ref{eq:X}) gives $\langle X(t)X(t')\rangle=\kB T\eta V\,\delta(t-t')$. Comparison with $\langle\xi\xi\rangle=2M\gamma\kB T\,\delta(t-t')$ gives
\begin{equation}
\gamma=\frac{\eta V}{2M}=\frac{16\pi G\eta}{c^2},
\label{eq:gamma}
\end{equation}
Hawking's damping rate of gravitational-wave energy in a viscous medium \cite{Hawking1966}. The End Matter obtains the same result from the response of the fluid, $\pi_{ij}=-\eta\dot h_{ij}$. The agreement checks the normalization of Table~\ref{tab:dict}; it is the Kubo relation, in which the same TT stress spectral function gives the shear viscosity and the absorption of low-energy gravitons \cite{PSS2001,KSS2005}, and whose noise sets the thermal emission of gravitational waves by a plasma, proportional to $\eta T$ at long wavelength \cite{GhiglieriLaine2015}.

\begin{table}[b]
\caption{Correspondence between the Caldeira--Leggett model and a transverse-traceless mode of geometry coupled to matter.}
\label{tab:dict}
\begin{ruledtabular}
\begin{tabular}{p{0.36\columnwidth}p{0.58\columnwidth}}
Caldeira--Leggett & Geometry coupled to matter\\
\hline
Coordinate $q$ & Amplitude of a TT mode, Eq.~(\ref{eq:mode})\\
Mass $M$ & $c^2V/32\pi G$, Eq.~(\ref{eq:M})\\
Potential $V(q)$ & $\frac12M\omega^2q^2$, $\omega=ck$\\
Bath $\{x_\alpha\}$ & Matter fields, radiation, plasma, phonons\\
Coupling $q\sum_\alpha C_\alpha x_\alpha$ & $qX$, Eqs.~(\ref{eq:Sint}) and (\ref{eq:X}); no free parameter\\
Spectral function $J(\omega)$ & $\Im\chi_{XX}(\omega)$, TT stress response, Eq.~(\ref{eq:J})\\
Friction $\gamma$ & $16\pi G\eta/c^2$ (hydrodynamic), Eq.~(\ref{eq:gamma})\\
Counterterm $\Delta V$ & Renormalization of $G$ and of the cosmological constant\\
\end{tabular}
\end{ruledtabular}
\end{table}

Let a strain $h_{ij}\propto e^{-i\omega t}$ induce the TT stress $\pi_{ij}=\chi(\omega)h_{ij}$, so that $\chi=i\omega\eta$ for a viscous fluid. In general \cite{BPP2017}
\begin{equation}
\gamma(\omega)=\frac{16\pi G}{c^2\omega}\Im\chi(\omega).
\label{eq:gammachi}
\end{equation}
In the relaxation-time approximation with collision time $\tau$ and kinetic pressure $P$,
\begin{equation}
\eta(\omega)=\frac{P\tau}{1+\omega^2\tau^2},\qquad \gamma(\omega)\le\gamma_{\max}=\frac{8\pi GP}{c^2\omega},
\label{eq:rta}
\end{equation}
with the maximum at $\omega\tau=1$, in agreement up to a factor of order unity with the bound of Baym, Patil, and Pethick \cite{BPP2017}. For $\omega\tau\gg1$ the damping falls as $(\omega\tau)^{-2}$. More generally, if the TT stress response is relaxational, a superposition of Debye processes of strengths $g_i\ge0$ and times $\tau_i$ on a static modulus $G_0$, then $\Im\chi=\sum_ig_i\omega\tau_i/(1+\omega^2\tau_i^2)\le G_\infty/2$, with $G_\infty=G_0+\sum_ig_i$ the high-frequency shear modulus, and
\begin{equation}
\gamma(\omega)\le\gamma_{\max}=\frac{8\pi GG_\infty}{c^2\omega}.
\label{eq:gmax}
\end{equation}
For a gas $G_\infty=P$; for solids the loss is usually anelastic, $\Im\chi\approx G_\infty/Q$ with quality factor $Q$. The bound excludes engineered resonant media, whose response near resonance is enhanced by their quality factor.

\textit{Decoherence exponent.}---A mode that starts in its vacuum and is weakly damped, $\int\gamma\,\dd t\ll1$, stays Gaussian and relaxes toward a thermal state with occupation
\begin{equation}
n(t)=\bar n(\omega)\left(1-e^{-\int\gamma\,\dd t}\right),
\label{eq:n}
\end{equation}
where $\bar n=(e^{\hbar\omega/\kB T}-1)^{-1}$; its purity is $1/(1+2n)$, its variance $1+2n$ times the vacuum variance, and its Glauber--Sudarshan distribution positive. We call the mode classical when the added noise is comparable to the vacuum noise, $n\gtrsim1$. For $\kB T\gg\hbar\omega$,
\begin{equation}
D(\omega)\equiv n=\frac{\kB T}{\hbar\omega}\int\gamma\,\dd t=\frac{16\pi G\kB T}{\hbar c^2\omega^2}\int\Im\chi\,\dd t,
\label{eq:D}
\end{equation}
the number of quanta that the environment has deposited: the thermal occupation times the fractional damping. The volume cancels. Equivalently, Eq.~(\ref{eq:Gdec}) with the separation of two independent draws from the vacuum, $(\Delta q)^2=\hbar/M\omega$, gives $\int\Gamma_\dec\,\dd t=D$, so superpositions of geometries that differ by a vacuum fluctuation are suppressed once $D\gtrsim1$; the two criteria differ only for $\kB T\lesssim\hbar\omega$ (Supplemental Material \cite{SM}). The thermal factor, $10^{10}$ or more for the modes below, is what makes geometric decoherence possible in weakly damped environments; without it $D\sim H/ck$, and sub-horizon modes would never decohere.

\textit{Decoherence length.}---A TT excitation crosses a body of size $L_\env$ in the light-crossing time, so the exposure is
\begin{equation}
t_{\mathrm{exp}}=\min(t_\env,L_\env/c),
\label{eq:texp}
\end{equation}
not the age $t_\env$ of the body; only homogeneous environments, such as the cosmological plasma, expose a mode for their full age. Because $D$ decreases with $\omega$, setting $D=1$ defines $\omega_\dec$ and the decoherence length $\lb_\dec=c/\omega_\dec$: longer modes are classical, shorter ones coherent. In the hydrodynamic regime, $\omega_\dec\tau\ll1$,
\begin{equation}
\lb_\dec=\frac{\MP^2c^2}{16\pi\int\eta\kB T\,\dd t},
\label{eq:lhydro}
\end{equation}
and in the collisionless regime, where $\Im\chi\approx P/\omega\tau$,
\begin{equation}
\lb_\dec=c\left[\frac{\hbar c^2\tau}{16\pi GP\kB T\,t}\right]^{1/3}.
\label{eq:lcoll}
\end{equation}
Since $\gamma\le\gamma_{\max}$, no relaxational environment does better than
\begin{equation}
\lb_\dec\ge\lb_{\min}=\left[\frac{\MP^2c^3}{8\pi\int G_\infty\kB T\,\dd t}\right]^{1/2}.
\label{eq:lmin}
\end{equation}
Equation~(\ref{eq:lmin}) is the central result: below $\lb_{\min}$ vacuum-level geometry remains coherent in any relaxational environment, whatever its collision physics. It depends explicitly on $G$ and only on $G_\infty$, $T$, and the exposure.

Two remarks delimit the result. The scalar and vector parts of the metric are fixed by the constraints; in the Newtonian limit $\nabla^2\Phi=4\pi G\rho$, so their superpositions are superpositions of matter, decohered by ordinary scattering far faster than by gravity \cite{JoosZeh1985,Zurek2003}. Equation~(\ref{eq:lmin}) concerns the vacuum-level TT geometry, which has no classical source; astrophysical gravitational waves are coherent states far from the vacuum. And decoherence is produced by an environment that has a rest frame, in which Eqs.~(\ref{eq:D})--(\ref{eq:lmin}) are evaluated; the decoherence length is frame dependent like the thermal wavelength of a gas, and no preferred frame is attributed to geometry.

\textit{Where geometry is classical.}---Table~\ref{tab:env} evaluates Eqs.~(\ref{eq:lhydro})--(\ref{eq:lmin}); in every row $\hbar\omega_\dec\ll\kB T$. Localized bodies do little, because a mode crosses them in a light-crossing time. In air, in the mantle, and in the solar core $\lb_\dec$ exceeds the size of the body by many orders of magnitude; for the longest mode that fits, $\lb=L_\env$, Eq.~(\ref{eq:D}) gives $D\sim3\times10^{-26}$ in air, $D\sim10^{-9}$ in the mantle for $Q=100$--$1000$, and $D\sim10^{-6}$ in the solar core, where the conclusion rests on the ion viscosity, 30--50~Pa\,s. Neutron-star cores are the only local environment that decoheres vacuum geometry. Their shear viscosity is dominated by electrons and muons scattering through Landau-damped transverse plasmons \cite{ShterninYakovlev2008,SchmittShternin2018}; at baryon density 0.6~fm$^{-3}$ and $10^8$~K, $\eta\approx7\times10^{18}$~Pa\,s for normal and $(5$--$8)\times10^{19}$~Pa\,s for superconducting protons, and Eq.~(\ref{eq:lhydro}) gives $\lb_\dec\approx0.2$--3~m, above the bound of 3~mm; the older neutron-scattering fit of Ref.~\cite{CutlerLindblom1987} gives $2\times10^{19}$~Pa\,s. Neutron superfluidity changes this little: mutual friction and entrainment act on relative motion of the neutron and charged components, which a gravitational wave does not induce at leading order because Eq.~(\ref{eq:Sint}) strains all components equally. Superfluid phonons \cite{ManuelTolos2011} are collisionless on meter scales below about $10^9$~K and, by Eq.~(\ref{eq:gmax}), contribute at most in proportion to their small pressure.

\begin{table*}[t]
\caption{Decoherence length of vacuum-level TT geometry with the exposure time (\ref{eq:texp}). A decoherence length larger than $L_\env$ means that the body decoheres vacuum geometry on no scale that fits inside it. Inputs are listed in the Supplemental Material \cite{SM}.}
\label{tab:env}
\begin{ruledtabular}
\begin{tabular}{p{0.23\textwidth}p{0.11\textwidth}p{0.13\textwidth}p{0.13\textwidth}p{0.13\textwidth}p{0.12\textwidth}}
Environment & Exposure & Bound $\lb_{\min}$, Eq.~(\ref{eq:lmin}) & Estimate $\lb_\dec$ & Size $L_\env$ & Regime\\
\hline
Air, 300~K, 1~atm (10~km) & $3\times10^{-5}$~s & $2\times10^{14}$~m & $3\times10^{29}$~m & $10^4$~m & Hydrodynamic\\
Earth mantle ($Q\approx300$) & 0.01~s & $5\times10^{9}$~m & $6\times10^{10}$~m & $3\times10^{6}$~m & Anelastic\\
Solar core & 0.6~s & $1\times10^{4}$~m & $1\times10^{14}$~m & $2\times10^{8}$~m & Hydrodynamic\\
Neutron-star core, $10^8$~K & $3\times10^{-5}$~s & 3~mm & 0.2--3~m & $10^4$~m & Hydrodynamic\\
Cosmic microwave background & 13.8~Gyr & $5\times10^{13}$~m & $4\times10^{18}$~m & Homogeneous & Collisionless\\
Radiation era, 1~MeV & $1/2H$ & 1~cm & 35--45~m ($\nu$) & Homogeneous & Collisionless\\
Radiation era, 100~GeV & $1/2H$ & $2\times10^{-10}$~m & & Homogeneous & \\
\end{tabular}
\end{ruledtabular}
\end{table*}

Today the only environment that exposes vacuum geometry for a cosmological time is the microwave background, which decoheres modes longer than about 100~pc; its Thomson collision time $\tau=1/(n_e\sigma_Tc)\approx2.5\times10^{20}$~s exceeds the age of the universe, so the collisionless estimate is an order of magnitude. In the radiation era the environment is self-gravitating, $8\pi GP/c^2=H^2$, and over a Hubble time $t=1/2H$ Eq.~(\ref{eq:lmin}) becomes
\begin{equation}
\lb_{\min}\simeq\left(2\lb_{\mathrm{th}}\frac{c}{H}\right)^{1/2}\propto\lP\left(\frac{\rhoP}{\rho}\right)^{3/8},
\label{eq:lrad}
\end{equation}
with $\lb_{\mathrm{th}}=\hbar c/\kB T$ and $\rho$ the mass density: the geometric mean of the thermal and Hubble lengths, scaling as $G^{-1/4}\rho^{-3/8}$. Classical vacuum geometry is possible only in the window $\lb_{\min}\lesssim\lb\lesssim c/H$, of width $(\TP/T)^{1/2}$, which closes if extrapolated to $T\sim\TP$, where $\lb_{\min}$ reaches $0.3\,\lP$; there $\hbar\omega\sim\kB T$ and the linear treatment fails, so this is an extrapolation. For free-streaming neutrinos near decoupling, $\tau\sim1/H$, Eq.~(\ref{eq:lcoll}) gives $\lb_\dec\sim[\lb_{\mathrm{th}}(c/H)^2]^{1/3}\approx35$~m at 1~MeV, or 45~m with only the neutrino pressure.

\textit{Primordial tensor modes.}---For a mode of present frequency $\omega_0$, both $\omega$ and $T$ scale as $1/a$, so $\kB T/\hbar\omega$ is conserved up to changes in the number of entropy degrees of freedom. With $\gamma\le\gamma_{\max}$, $G_\infty\simeq P$, and $8\pi GP/c^2\le H^2$, which holds since $P\le\rho c^2/3$, Eq.~(\ref{eq:D}) gives for the sub-horizon evolution
\begin{equation}
D\le\frac{\kB T_0}{\hbar\omega_0}\int\frac{H}{\omega}\,\dd\ln a\lesssim\frac{\lb_0}{\lb_{\mathrm{th},0}},
\label{eq:prim}
\end{equation}
with $\lb_{\mathrm{th},0}=\hbar c/\kB T_0\approx0.84$~mm, $T_0=2.725$~K, and $\lb_0=c/\omega_0$; after horizon entry $H/\omega$ falls as $1/a$ in the radiation era, so the integral is of order unity \cite{SM}. Vacuum-scale superpositions of primordial tensor modes with $\lb_0\lesssim0.84$~mm, frequency above $\kB T_0/2\pi\hbar\approx57$~GHz, can never have been decohered by any thermal environment. Here $G$ has canceled against $H$ through the Friedmann equation: the environment's own gravity sets the expansion rate. Compact bodies do not evade the bound: at $\lb_0=\lb_{\mathrm{th},0}$ one passage through a solar core adds $\Delta D\approx4\times10^{-15}$ and through a neutron-star core $\Delta D\approx0.06$, and a Hubble-length line of sight meets them with probabilities of order $10^{-15}$ and $10^{-27}$.

Takeda and Tanaka found by explicit calculation for a thermal scalar that decoherence of gravitational waves is stronger at lower frequency and higher reheating temperature, and negligible below an amplitude threshold \cite{TakedaTanaka2025}. Their criterion concerns superpositions of classical amplitudes; Eq.~(\ref{eq:prim}) concerns vacuum-level superpositions and holds for any relaxational environment. Modes that exit the horizon during inflation are squeezed, with squeezing parameter $r$, and along the amplified quadrature
\begin{equation}
D\to e^{2r}D,
\label{eq:squeeze}
\end{equation}
so they decohere far more easily \cite{KPS1998,SM,GrishchukSidorov1990}. The threshold applies without enhancement to modes that were never squeezed, in particular above the maximal frequency of inflationary tensors, roughly $10^8$ to $10^{10}$~Hz \cite{Aggarwal2021}. Primordial vacuum geometry above that frequency is predicted to remain coherent today.

\textit{Discussion.}---Proposals to witness entanglement generated by gravity \cite{Bose2017,MarlettoVedral2017} use the constrained Newtonian field, whose coherence is that of the matter. For the dynamical sector, a 1~m mode crosses a 1~m apparatus in air in 3~ns, and Eq.~(\ref{eq:D}) gives $D\sim3\times10^{-34}$: geometry itself provides no environmental decoherence channel in such experiments. The friction (\ref{eq:gamma}) and its kinetic generalization (\ref{eq:gammachi}) reproduce the classical damping of gravitational waves by matter \cite{Hawking1966,BPP2017}; the damping of tensor modes by free-streaming neutrinos \cite{Weinberg2004} is an effect of the mean anisotropic stress, whereas decoherence is produced by its fluctuations. Where modes have decohered, the reduced dynamics becomes the Einstein--Langevin equation of stochastic gravity \cite{HuVerdaguer2008}, $G_{\mu\nu}[\bar g+h]=(8\pi G/c^4)(\langle T_{\mu\nu}\rangle+\xi_{\mu\nu})$ with Gaussian noise of correlator $N$, the analog of the CL Langevin equation, and the metric carries a classical stochastic amplitude $\delta g_L\approx(8/\pi)^{1/2}(\lP/L)(1+2n)^{1/2}$ on scales $L\gtrsim\lb_\dec$ \cite{SM,MTW}. Decoherence therefore changes the statistics of the metric fluctuations, not the mean metric or Newton's constant, which are fixed by $\langle T_{\mu\nu}\rangle$ and by the universality of Eq.~(\ref{eq:Sint}). Its most striking consequence is that each decohered region acquires one definite realization of the classical random metric. Because $\lb_\dec$ depends on the local environment and on its history, different regions of the universe carry different classical metrics that share the same mean and the same statistics but not the same pattern, while geometry on scales below $\lb_\dec$ remains a coherent quantum vacuum. The primordial perturbations are the familiar example: decoherence of the squeezed modes leaves our Hubble patch with the single realization imprinted on the microwave background, and other patches with others \cite{KPS1998,KieferQG}. The structure and consequences of this classical random geometry will be discussed elsewhere.

The treatment is linear in $h$ about a classical background and assumes local equilibrium; the Planck epoch requires a nonperturbative treatment, and nonequilibrium environments the full noise kernel. Within these limits the emergence of classical geometry is a problem in quantum dissipation, with Newton's constant as the inverse stiffness of the geometric oscillators, and the decoherence length is fixed by $G$ and by the transport properties and history of the environment.

\begin{acknowledgments}
This research is supported by the Ministry of Education, Singapore, under its funding for the Research Centre of Excellence award to the Institute for Functional Intelligent Materials, Project No.~EDUNC-33-18-279-V12-IFIM.
\end{acknowledgments}

\section*{End Matter}

\textit{Coupling.}---By the equivalence principle $S_m$ depends on geometry only through $g_{\mu\nu}$, and the Hilbert definition $T^{\mu\nu}=(2c/\sqrt{-g})\,\delta S_m/\delta g_{\mu\nu}$ makes $T^{00}$ the energy density. The functional Taylor expansion about flat space, $\bar g_{\mu\nu}=\mathrm{diag}(-1,1,1,1)$, at fixed matter fields is then, identically,
\begin{equation}
S_m[\bar g+h]=S_m[\bar g]+\frac{1}{2c}\int\dd^4x\,h_{\mu\nu}T^{\mu\nu}+S_m^{(2)}[h]+O(h^3),
\label{eq:Taylor}
\end{equation}
so the factor $\frac12$ is not a choice. For a particle of mass $m$ in a TT field, $S=-mc^2\int\dd t\,[1-v^2/c^2-h_{ij}v^iv^j/c^2]^{1/2}$ has the linear term $\frac12\int\dd t\,\gamma_vmv^iv^jh_{ij}$, with $\gamma_v=(1-v^2/c^2)^{-1/2}$, so $T^{ij}=\sum_a\gamma_am_av_a^iv_a^j\delta^3(\mathbf{x}-\mathbf{x}_a)$ with the same coefficient for every particle. Under $h_{\mu\nu}\to h_{\mu\nu}+\partial_\mu\zeta_\nu+\partial_\nu\zeta_\mu$ the linear term changes by $-(1/c)\int\dd^4x\,\zeta_\nu\partial_\mu T^{\mu\nu}$, which vanishes because diffeomorphism invariance and the matter equations give $\partial_\mu T^{\mu\nu}=0$. A coupling $\sum_s\kappa_sT^{\mu\nu}_s$ with species-dependent $\kappa_s$ would require each $T^{\mu\nu}_s$ to be conserved separately, which fails once species exchange momentum; the coupling is universal \cite{Weinberg1964}. For static dust in a weak field, $g_{00}=-(1+2\Phi/c^2)$, the linear term is $-\int\dd t\,\dd^3x\,\rho\Phi$. A nonminimal term $\propto\xi_R\int\sqrt{-g}R\phi^2$ adds to $T^{ij}$ the improvement term $\propto\xi_R(\delta_{ij}\partial_\lambda\partial^\lambda-\partial_i\partial_j)\phi^2$, which gives zero against a TT field after integration by parts.

\textit{Quadratic action.}---To second order about flat space $S_\EH$ is, up to boundary terms, the Fierz--Pauli action
\begin{align}
S^{(2)}=\frac{c^3}{64\pi G}\int\dd^4x\,\big[&-\partial_\lambda h_{\mu\nu}\partial^\lambda h^{\mu\nu}+2\partial_\mu h^{\mu\lambda}\partial^\nu h_{\nu\lambda}\nonumber\\
&-2\partial_\mu h^{\mu\nu}\partial_\nu h+\partial_\lambda h\,\partial^\lambda h\big],
\label{eq:FP}
\end{align}
with $h=h^\mu{}_\mu$. For TT fields only the first term survives and gives $(c^2/64\pi G)\int\dd t\,\dd^3x\,[\dot h_{ij}\dot h_{ij}-c^2\partial_lh_{ij}\partial_lh_{ij}]$. Varying it together with Eq.~(\ref{eq:Sint}) gives
\begin{equation}
c^{-2}\ddot h_{ij}-\nabla^2h_{ij}=(16\pi G/c^4)\,\Lambda_{ij,kl}T^{kl},
\label{eq:lin}
\end{equation}
with $\Lambda$ the TT projector: the TT part of the linearized Einstein equation. Rescaling either the kinetic term or the coupling alone would change the $G$ measured by the source, so their relative normalization is that of general relativity. In a periodic box, $h_{ij}=\sum'_{\mathbf{k},\lambda}\varepsilon^\lambda_{ij}[q^c_{\mathbf{k}\lambda}\cos(\mathbf{k}\cdot\mathbf{x})+q^s_{\mathbf{k}\lambda}\sin(\mathbf{k}\cdot\mathbf{x})]$ over half of $\mathbf{k}$ space, with $\varepsilon^\lambda_{ij}\varepsilon^{\lambda'}_{ij}=2\delta_{\lambda\lambda'}$; since $\int_V\cos^2=\int_V\sin^2=V/2$, the action separates into independent oscillators with $M=c^2V/32\pi G$ and $\omega=ck$, Eq.~(\ref{eq:M}), and Eq.~(\ref{eq:Sint}) into $\sum\int\dd t\,qX$, Eq.~(\ref{eq:X}). With $p=M\dot q$, $H_q=p^2/2M+\frac12M\omega^2q^2-qX+H_\env+\Delta H$, where $\Delta H$ comes from $S_m^{(2)}$: the form of Eq.~(\ref{eq:CL}), including the sign of the coupling.

\textit{Bath.}---For an environment in a stationary state at temperature $T$, isotropy gives $\langle T^{ij}\rangle=P\delta_{ij}$ and $\langle X\rangle=0$. The cumulant expansion to second order, with $\Delta q=q-q'$ and $\bar q=(q+q')/2$, gives
\begin{align}
\ln\mathcal{F}={}&-\frac{1}{2\hbar^2}\iint\dd t\,\dd t'\,\Delta q(t)\,\nu(t-t')\,\Delta q(t')\nonumber\\
&+\frac{i}{\hbar}\iint\dd t\,\dd t'\,\Delta q(t)\,\chi_{XX}(t-t')\,\bar q(t'),
\label{eq:lnF}
\end{align}
with $\nu(t)=\frac12\langle\{X(t),X(0)\}\rangle_\env$ and $\chi_{XX}(t)=(i/\hbar)\theta(t)\langle[X(t),X(0)]\rangle_\env$, the retarded response of $X$ to $q$. Substituting Eq.~(\ref{eq:mode}) into Eq.~(\ref{eq:FV}) gives the first line, since $\iint\Delta h\,N\,\Delta h=4\iint\Delta q\,\nu\,\Delta q$. For the bath of Eq.~(\ref{eq:CL}), $\Im\chi_{\xi\xi}(\omega)=J(\omega)$ for $\omega>0$; in equilibrium the FDT gives $\nu(\omega)=\hbar\Im\chi_{XX}(\omega)\coth(\hbar\omega/2\kB T)$ and Kramers--Kronig fixes $\Re\chi_{XX}$. Since Eq.~(\ref{eq:lnF}) depends on the environment only through $\nu$ and $\chi_{XX}$, any environment is, to this order, a CL bath with
\begin{equation}
J(\omega)=\Im\chi_{XX}(\omega).
\label{eq:J}
\end{equation}
The $n$th cumulant of $X$, an integral of a local operator, is proportional to $V$ and enters with $(\Delta q/\hbar)^n$, where $(\Delta q)^2\sim\hbar/M\omega\propto G/V$; the $n$th term scales as $V(G/V)^{n/2}$, so Eq.~(\ref{eq:lnF}) is exact at leading order in $G$.

\textit{Friction from the response.}---Equation~(\ref{eq:lnF}) generates $M\ddot q+M\omega^2q-\int\chi_{XX}(t-t')q(t')\,\dd t'=\xi$, so for weak damping $M\gamma=\Im\chi_{XX}(\omega)/\omega$ and $\Delta\omega^2=-\Re\chi_{XX}(\omega)/M$. The stress $\pi_{ij}=\chi h_{ij}$ induced by the mode gives $\chi_{XX}=(V/2)\chi$ and hence Eq.~(\ref{eq:gammachi}). For a viscous fluid at rest in TT coordinates the shear rate is $\frac12\dot h_{ij}$, so $\pi_{ij}=-\eta\dot h_{ij}$ \cite{Weinberg2004}, $\chi=i\omega\eta$, and $\gamma=\eta V/2M=16\pi G\eta/c^2$, which is Eq.~(\ref{eq:gamma}) obtained from the response instead of the noise; at high temperature the FDT gives back $\nu(\omega)=2\kB T\Im\chi_{XX}/\omega=\kB T\eta V$. The reactive part and $S_m^{(2)}$ shift $\omega^2$ by at most of order $16\pi GG_\infty/c^2$, a relative correction $(H/\omega)^2$ in the cosmological plasma; this is the analog of $\Delta V$.

\end{document}


\title{Supplemental Material for ``Quantum Brownian motion of geometry''}

\author{A. H. Castro Neto}
\affiliation{Institute for Functional Intelligent Materials, National University of Singapore, 4 Science Drive 2, Singapore 117544}
\affiliation{Department of Materials Science and Engineering,\\ National University of Singapore, Singapore 117575}
\affiliation{Department of Physics, National University of Singapore, Singapore 117551}

\maketitle

Equation numbers without the prefix S refer to the Letter, including its End Matter [Eqs.~(22)--(26)]. Conventions are those of the Letter: signature $(-,+,+,+)$, $x^\mu=(ct,\mathbf{x})$, $\dd^4x=c\,\dd t\,\dd^3x$, $\lP=(\hbar G/c^3)^{1/2}$.

\section*{S1.\quad The graviton vacuum}

\textit{State.}---Expanding around flat space, the TT part of the quadratic Einstein--Hilbert action describes one oscillator of mass $M=c^2V/32\pi G$ and frequency $\omega=ck$ per real mode amplitude and polarization. The ground state is the Gaussian wave functional
\begin{equation}
\Psi_0[h^{\mathrm{TT}}]=\mathcal{N}\exp\left[-\frac{c^3}{64\pi G\hbar}\int\frac{\dd^3k}{(2\pi)^3}\,|\mathbf{k}|\,|\tilde h^{\mathrm{TT}}_{ij}(\mathbf{k})|^2\right],
\end{equation}
with $\mathcal{N}$ a normalization constant and $\tilde h_{ij}(\mathbf{k})=\int\dd^3x\,e^{-i\mathbf{k}\cdot\mathbf{x}}h_{ij}(\mathbf{x})$. It solves the linearized Wheeler--DeWitt constraint for TT perturbations of flat space and is Lorentz invariant.

\textit{Vacuum width.}---For the mode of Eq.~(4),
\begin{equation}
\langle q^2\rangle_0=\frac{\hbar}{2M\omega}=\frac{16\pi G\hbar}{c^2V\omega}.
\end{equation}
Two independent draws differ by $\langle(q_1-q_2)^2\rangle=2\langle q^2\rangle_0=\hbar/M\omega$, the separation used in the Letter. It scales as $1/V$, which is why the volume cancels in $D$.

\textit{Metric amplitude.}---Summing over modes and both polarizations, the equal-time correlator of the field $\bar h_{ij}$ smoothed with a Gaussian window of width $L$ is
\begin{equation}
\langle\bar h_{ij}\bar h_{ij}\rangle_L=\frac{32\pi G\hbar}{c^3}\int\frac{\dd^3k}{(2\pi)^3}\,\frac{e^{-k^2L^2}}{k}=\frac{8}{\pi}\frac{\lP^2}{L^2},
\end{equation}
so $\delta g_L=(8/\pi)^{1/2}\lP/L\approx1.6\,\lP/L$, the classic estimate $\delta g\sim\lP/L$ \cite{MTW}. A decohered mode with occupation $n$ has variance $1+2n$ times the vacuum value, which gives the amplitude $\delta g_L(1+2n)^{1/2}$ quoted in the Letter.

\textit{Squeezed states.}---For squeezing parameter $r$ the variance along the amplified quadrature is $e^{2r}\hbar/2M\omega$, and superpositions separated by the corresponding typical fluctuation decohere with exponent $e^{2r}D$, Eq.~(21). In terms of the state, isotropic environmental noise $n$ added to the squeezed covariance matrix gives purity $[(1+2ne^{2r})(1+2ne^{-2r})]^{-1/2}\simeq(1+2e^{2r}n)^{-1/2}$. Modes that exit the horizon during inflation acquire $e^r$ of order $a_{\mathrm{end}}/a_{\mathrm{exit}}$ \cite{KPS1998,GrishchukSidorov1990}.

\section*{S2.\quad General form of the decoherence exponent}

For one mode the modulus of Eq.~(25) is $|\mathcal{F}|=\exp[-(1/2\hbar^2)\iint\Delta q(t)\,\nu(t-t')\,\Delta q(t')\,\dd t\,\dd t']$. For white noise, $\nu=2M\gamma\kB T\,\delta(t-t')$, and a static separation $\Delta q$ this gives $\Gamma_\dec$ of Eq.~(2); for a separation oscillating at $\omega$ the time average of $\Delta q(t)^2$ adds a factor of order unity. For colored noise the relevant quantity is the noise spectrum at the mode frequency, $\nu(\omega)=M\gamma(\omega)\hbar\omega\coth(\hbar\omega/2\kB T)$, which reduces to $2M\gamma\kB T$ at high temperature. With $(\Delta q)^2=\hbar/M\omega$ the exponent for a vacuum-scale separation is
\begin{equation}
D_{\mathrm{sep}}(\omega)=\frac12\coth\!\left(\frac{\hbar\omega}{2\kB T}\right)\int\gamma(\omega,t)\,\dd t.
\end{equation}
The occupation of a mode that starts in its vacuum is, by Eq.~(13), $n=\bar n(1-e^{-\int\gamma\,\dd t})\simeq\bar n\int\gamma\,\dd t$. Since $\frac12\coth(\hbar\omega/2\kB T)=\bar n+\frac12$, the two measures differ by $\frac12\int\gamma\,\dd t$, the contribution of spontaneous emission, which suppresses superpositions but leaves the vacuum invariant. They coincide for $\kB T\gg\hbar\omega$, the regime of every entry of Table~II, and both allow $T$ and $\gamma$ to vary along the exposure.

\section*{S3.\quad Relaxation-time response}

In the relaxation-time approximation the TT stress induced in a gas with equilibrium distribution $f(E)$, energy $E$, momentum $\mathbf{p}$, and collision time $\tau$ by a strain $h_{ij}\propto e^{-i\omega t}$ is $\pi_{ij}=[i\omega\tau/(1-i\omega\tau)]\,I\,h_{ij}$, with
\begin{equation}
I=\int\frac{\dd^3p}{(2\pi\hbar)^3}\,\frac{(p_xp_yc^2)^2}{E^2}\left(-\frac{\partial f}{\partial E}\right),
\end{equation}
equal to $P$ for a nonrelativistic gas and to $P$ up to a factor of order unity for a relativistic one. For $\omega\tau\ll1$ this is $\pi_{ij}=-\eta\dot h_{ij}$ with $\eta=P\tau$. Hence $\Im\chi=\omega\tau P/(1+\omega^2\tau^2)\le P/2$, with equality at $\omega\tau=1$, and $|\Re\chi|\le P$, which gives Eqs.~(11) and, for a superposition of such processes, (12). For $\omega\tau\gg1$, $\Im\chi\approx P/\omega\tau$, the input to Eq.~(17); the full relativistic kinetic theory \cite{BPP2017} changes it by a factor of order unity.

\section*{S4.\quad Inputs for Table II}

Exposure times are $L_\env/c$ for localized bodies. All values are evaluated in the rest frame of each environment and are order-of-magnitude estimates.

\textit{Air}: $\eta=1.8\times10^{-5}$~Pa\,s, $G_\infty=P=10^5$~Pa, $T=300$~K, $L_\env=10$~km.

\textit{Earth mantle}: shear modulus $G_\infty\simeq7\times10^{10}$~Pa, anelastic quality factor $Q\approx300$ (seismic $Q_\mu\approx80$--600), $T=2000$~K, $L_\env=3000$~km; $\Im\chi\approx G_\infty/Q$ gives $\lb_\dec=[\hbar c^4Q/(16\pi GG_\infty\kB T\,t)]^{1/2}$.

\textit{Solar core}: $T=1.57\times10^7$~K, $P=2.5\times10^{16}$~Pa, ion collision time $\tau\approx2\times10^{-15}$~s, so $\eta\approx P\tau\approx50$~Pa\,s, consistent with the Spitzer ion viscosity of about 30~Pa\,s and larger than the radiative viscosity of about 3~Pa\,s; $L_\env\approx0.25\,R_\odot$ with $R_\odot$ the solar radius, giving $\omega_\dec\tau\sim10^{-20}$. The bound $\lb_{\min}$ alone would allow decoherence of core-sized modes, so the conclusion rests on the viscosity, which would have to be six orders of magnitude larger. Turbulent eddy viscosity does not qualify, because it is not thermal noise at the local temperature and its turnover times exceed $1/\omega$ by many orders of magnitude.

\textit{Neutron-star core}: $G_\infty\sim P\sim10^{33}$~Pa, $\rho=10^{15}$~g\,cm$^{-3}$, $T=10^8$~K, baryon density 0.6~fm$^{-3}$ with proton fraction 0.12 in beta equilibrium with electrons and muons; lepton viscosity from the transverse-plasmon collision frequencies of Ref.~\cite{ShterninYakovlev2008}, which agree with the fits of Ref.~\cite{SchmittShternin2018} [their Eqs.~(73) and (79)]; proton gap $\Delta=1.76\,\kB T_{cp}$ with critical temperature $T_{cp}=10^9$--$5\times10^9$~K; proton effective mass $m_p^*=0.8\,m_N$ with $m_N$ the nucleon mass; $L_\env=10$~km. This gives $\eta\approx7\times10^{18}$~Pa\,s ($\propto T^{-5/3}$) for normal protons and $(5$--$8)\times10^{19}$~Pa\,s ($\propto T^{-2}$) for superconducting protons in the London or Pippard limit, and $\lb_\dec\approx0.2$--3~m, rising to 1--13~m at 0.32~fm$^{-3}$ (proton fraction 0.07). The decoherence length scales as $T^{2/3}$ for normal and as $T$ for superconducting protons. The hydrodynamic regime holds, $\omega_\dec\tau\lesssim10^{-4}$. Entrainment changes the effective masses and $\eta$ by factors of order unity \cite{ShterninYakovlev2008}; superfluid phonons carry $\eta\propto T^{-5}$ \cite{ManuelTolos2011} but are collisionless on the relevant scales below about $10^9$~K; electron scattering by flux tubes in a type-II proton superconductor, not included, would lower $\eta$ and lengthen $\lb_\dec$.

\textit{Cosmic microwave background}: photon pressure at $T_0=2.725$~K, $\tau=1/(n_e\sigma_Tc)\approx2.5\times10^{20}$~s with free-electron density $n_e=0.2$~m$^{-3}$ and Thomson cross section $\sigma_T$, $t=13.8$~Gyr, giving $\omega_\dec\tau\approx2\times10^{10}$ and $\lb_\dec\approx140$~pc.

\textit{Radiation era}: relativistic plasma with $g_*=10.75$ at 1~MeV and 106.75 at 100~GeV, $t=1/2H$; for neutrinos at 1~MeV, $\tau\sim1/H$, and restricting $P$ to the neutrino partial pressure raises $\lb_\dec$ from 34 to 43~m.

\section*{S5.\quad Primordial bound}

\textit{The integral in Eq.~(20).}---For a mode entering the horizon at $a_e$ in the radiation era, $H/\omega=a_e/a$ for $a>a_e$, and $\int(H/\omega)\,\dd\ln a=1$. If the mode enters in the matter era, $H/\omega=(a_e/a)^{1/2}$ and the integral is 2, but the kinetic pressure of the colliding species is then much smaller than $\rho c^2$, which strengthens the bound. Changes in $g_{*s}$ modify $\kB T/\hbar\omega$ by at most $(g_{*s}/3.91)^{1/3}\approx3$ between the electroweak epoch and today.

\textit{Compact bodies.}---At $\lb_0=\lb_{\mathrm{th},0}$ and maximal damping, $\gamma_{\max}=8\pi GP/c^2\omega$, one passage through a body of temperature $T$, pressure $P$, and size $L$ adds $\Delta D=(T/T_0)(8\pi GP/c^2\omega_0)(L/c)$, since $\kB T_0/\hbar\omega_0=1$ at this wavelength and $\omega/T$ is the same in the body frame up to Doppler factors of order unity. This gives $\Delta D\approx4\times10^{-15}$ for the solar core and 0.06 for a neutron-star core. With $10^{11}$ stars and $10^8$ neutron stars per galaxy and $10^{-2}$ galaxies per Mpc$^3$, a line of sight of one Hubble length meets a stellar core with probability $\approx4\times10^{-16}$ and a neutron star with probability $\approx10^{-27}$.

\section*{S6.\quad Counterterm and domain of validity}

\textit{Counterterm.}---The reactive response $\Re\chi_{XX}$ and the terms $\Delta H$ from $S_m^{(2)}$ shift the mode frequency. For a relaxational medium $|\Re\chi|\le G_\infty$, so $|\Delta\omega^2|\le16\pi GG_\infty/c^2$. For a perfect fluid, whose Lagrangian density is its pressure, $\sqrt{-g}=1-\frac14h_{ij}h_{ij}+O(h^3)$ for a TT field gives $S_m^{(2)}=-\frac14\int\dd t\,\dd^3x\,Ph_{ij}h_{ij}$, a shift $\Delta\omega^2=16\pi GP/c^2$ of the same order. In the cosmological plasma $8\pi GP/c^2\le H^2$, so both shifts are of relative order $(H/\omega)^2$ and belong to the evolution of tensor modes on the background; they are the analog of $\Delta V$ and, in the full theory, renormalize $G$ and the cosmological constant.

\textit{Domain of validity.}---(i) Linearity in $h$: cubic terms of $S_\EH$ and $S_m$ are smaller by a factor of order $\delta g_L$. (ii) Gaussian truncation: exact at leading order in $G$ (End Matter). (iii) Flat background: corrections of relative order $(H\lb/c)^2$. (iv) Rest frame: $\nu$ and $\chi_{XX}$ are evaluated in the rest frame of the environment. (v) Weak damping: evaluating the response at the mode frequency requires $\gamma\ll\omega$; Eq.~(25) itself does not require the Markov approximation. The scalar and vector parts of $h_{\mu\nu}$ are fixed by the constraints and are not part of the correspondence.